\def\hidemarks{}
\def\withsi{}
\documentclass[aip,jcp,reprint]{revtex4-2} %

\newif\ifappendsi
\ifdefined\withsi \appendsitrue \fi

\usepackage[english]{babel}
\usepackage{amssymb}
\usepackage[fleqn]{mathtools}
\usepackage{color}
\usepackage{xr-hyper}
\usepackage{hyperref}
\usepackage{physics}
\usepackage{csquotes}
\usepackage[capitalise]{cleveref}
\usepackage{etoolbox}

\makeatletter
\def\author@footnotes#1{%
  \begingroup
    \def\@join##1##2##3{%
      ##2\@if@empty{##2}{}{\comma@space}\frontmatter@footnote{##3}}%
    #1%
  \endgroup}
\patchcmd{\doauthor}{\frontmatter@footnote{#2}}{\author@footnotes{#2}}{}%
  {\PackageWarning{preamble}{Could not patch \string\doauthor}}
\makeatother

\newcommand{\manuscripttitle}{MAICoS:\ A toolkit for the Molecular Analysis
of Interfacial and Confined Systems}

\newif\ifshowmarks \showmarkstrue
\ifdefined\hidemarks \showmarksfalse \fi
\makeatletter
\ifshowmarks
  \DeclareRobustCommand{\reviewmark}[2]{{\color{#1}#2}}

\else
  \DeclareRobustCommand{\reviewmark}[2]{\@bsphack\@esphack}

\fi
\makeatother

\ifappendsi
  \usepackage{graphicx}
  \makeatletter
  \def\si@newlabel#1#2{\si@@newlabel{#1}#2{}{}{}{}{}\si@end}
  \def\si@@newlabel#1#2#3#4#5#6#7\si@end{%
    \expandafter\xdef\csname r@si-#1\endcsname{%
      \unexpanded{{#2}{#3}{#4}}%
      {\ifx\relax#5\relax\else si.\si@page#3SS\si@end\fi}{}}}
  \def\si@page#1S#2S#3\si@end{#2}
  \begingroup
    \let\newlabel\si@newlabel
{No si-labels.tex: references to the SI
        are undefined. Run `make pdfs` first}}
  \endgroup
  \IfFileExists{supplemental_info.pdf}
    {\def\sipdf{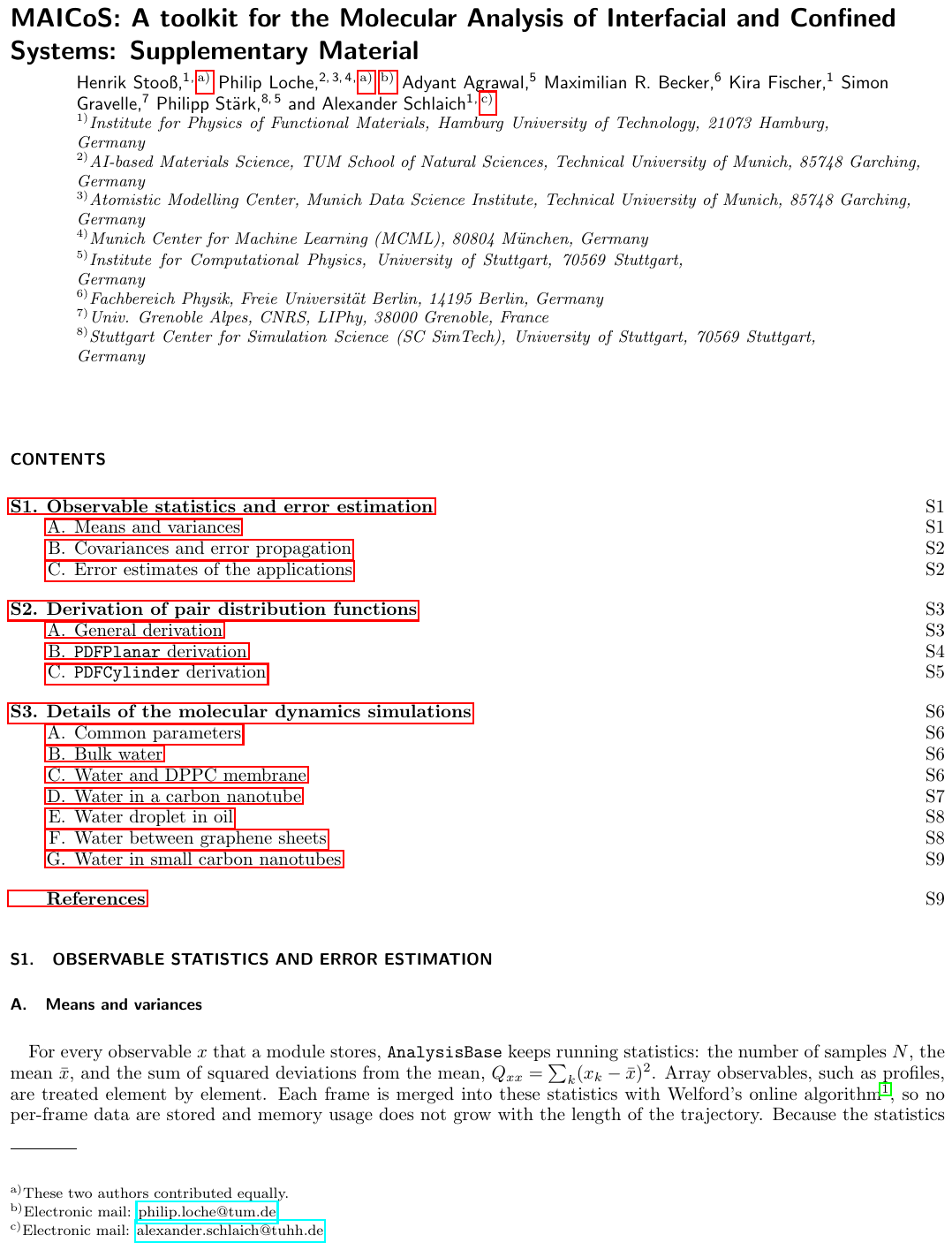}}
    {\def\sipdf{supplemental_info.pdf}}
  \usepackage{refcount}
  \setrefcountdefault{2147483647}%
  \def\si@nohead#1{%
    \expandafter\let\csname si@\string#1\endcsname#1%
    \edef#1{\noexpand\ifnum\noexpand\c@page<\noexpand\getpagerefnumber{si@first}%
      \relax\expandafter\noexpand\csname si@\string#1\endcsname\noexpand\fi}}
  \newcount\si@n
  \newcommand{\appendsipages}{%
    \onecolumngrid%
    \clearpage
    \si@nohead\@oddhead \si@nohead\@evenhead
    \si@nohead\@oddfoot \si@nohead\@evenfoot
    \pdfximage{\sipdf}%
    \edef\si@pages{\the\pdflastximagepages}%
    \si@n=\z@
    \loop\ifnum\si@n<\si@pages\relax
      \advance\si@n\@ne
      \noindent\hypertarget{si.\the\si@n}{}%
      \ifnum\si@n=\@ne \label{si@first}\fi
      \rlap{\hspace*{-\dimexpr1in+\hoffset+\oddsidemargin\relax}%
        \raisebox{\dimexpr\topskip+1in+\voffset+\topmargin+\headheight+\headsep
          -\paperheight\relax}[\z@][\z@]{%
          \includegraphics[page=\the\si@n]{\sipdf}}}%
      \clearpage
    \repeat}
  \makeatother
\else
\fi

\begin{document}

\title{\manuscripttitle}
\author{Henrik Stooß}
\thanks{These two authors contributed equally.}
\affiliation{Institute for Physics of Functional Materials, Hamburg University of
Technology, 21073 Hamburg, Germany}

\author{Philip Loche}
\thanks{These two authors contributed equally.}
\email{philip.loche@tum.de}
\affiliation{AI-based Materials Science, TUM School of
Natural Sciences, Technical University of Munich, 85748 Garching, Germany}
\affiliation{Atomistic Modelling Center, Munich Data Science Institute,
Technical University of Munich, 85748 Garching, Germany}
\affiliation{Munich Center for Machine Learning (MCML),
80804 München, Germany}

\author{Adyant Agrawal}
\affiliation{Institute for Computational Physics, University of Stuttgart, 70569
Stuttgart, Germany}

\author{Maximilian R. Becker}
\affiliation{Fachbereich Physik, Freie Universität Berlin, 14195 Berlin, Germany}

\author{Kira Fischer}
\affiliation{Institute for Physics of Functional Materials, Hamburg University of
Technology, 21073 Hamburg, Germany}

\author{Simon Gravelle}
\affiliation{Univ. Grenoble Alpes, CNRS, LIPhy, 38000 Grenoble, France}

\author{Philipp Stärk}
\affiliation{Stuttgart Center for Simulation Science (SC SimTech), University of
Stuttgart, 70569 Stuttgart, Germany}
\affiliation{Institute for Computational Physics, University of Stuttgart, 70569
Stuttgart, Germany}

\author{Alexander Schlaich}
\email{alexander.schlaich@tuhh.de}
\affiliation{Institute for Physics of Functional Materials, Hamburg University of
Technology, 21073 Hamburg, Germany}

\begin{abstract}
  We present MAICoS (Molecular Analysis for Interfacial and Confined Systems), an
  open-source Python library for analyzing molecular simulations of interfacial and
  confined systems. Built on MDAnalysis, MAICoS computes density, velocity, orientation,
  and dielectric profiles in planar, cylindrical, and spherical geometry as well as
  planar and cylindrical pair distribution functions. All analyses build on common
  geometric base classes, which provide the coordinate transformation, the spatial
  discretization, and statistical error estimates that can include the covariances
  between observables.
  New analyses inherit this infrastructure directly.
  Physical unit tests against analytically known results safeguard all modules. Since
  all geometries are treated within the same framework, interfacial quantities of
  different systems become quantitatively comparable. Here, we demonstrate this for water at
  a lipid bilayer, in carbon nanotubes, between graphene sheets, and for a water droplet in
  hexane.
  Consistently constructed Gibbs and dielectric dividing surfaces show that the axial
  dielectric dividing surface in a carbon nanotube lies $2.0 \pm 0.1\,$Å outside the
  Gibbs dividing surface, as at planar graphene, whereas at the lipid bilayer both
  dielectric dividing surfaces lie inside it.
  For the droplet, the Laplace compression of the water core yields an interfacial
  tension of $49\,\mathrm{mN\,m^{-1}}$, close to the experimental value, and the
  electrostatic interfacial potential of $-0.35\,$V agrees with that of the planar
  water--hexane interface.
  Spatially resolved pair distribution functions show how the hydrogen-bond network flattens at
  graphene and how water in narrow nanotubes forms stacked rings and helical chains.
  Besides presenting MAICoS itself, we show how the performed analyses can serve
  as input for effective models relevant for coarse-graining and analytical
  theories.
\end{abstract}

\date\today

\maketitle

\section{Introduction}

Interfacial and confined systems, such as biological membranes, nanoparticles, thin
films, or porous media, are central to many fields of science, including physics,
chemistry, materials science, and biology\cite{wollInterfacialSystemsChemistry2009,
darlingPerspectiveInterfacialMaterials2018, gonellaWaterChargedInterfaces2021, huberSoftMatterHard2015, kavokineFluidsNanoscaleContinuum2021}.
Their unique properties can be exploited, e.g., for catalysis, separation, energy
storage/conversion, or depollution\cite{shollSevenChemicalSeparations2016, vandervoortIntroductionPorousMaterials2019}, yet
the microscopic phenomena that are responsible for their unconventional structure, phase
behavior, transport, and reactivity often challenge existing theoretical formalisms
\cite{kavokineFluidsNanoscaleContinuum2021,bocquetNanofluidicsBulkInterfaces2010}. To effectively characterize these
systems, it is often necessary to extract position-dependent observables such as
mass/charge/electron densities, molecular orientations, dielectric permittivity,
or velocity profiles\cite{israelachviliIntermolecularSurfaceForces1992,
fumagalliAnomalouslyLowDielectric2018, briscoeBoundaryLubricationWater2006}.
Molecular simulations, and in particular molecular dynamics
(MD)\cite{frenkelUnderstandingMolecularSimulation2002},
have proven to be a powerful tool allowing for the study of interfacial and confined
systems, where position-dependent observables are straightforwardly accessible.
Since their first applications in the 1950s and 1960s\cite{alderPhaseTransitionHard1957,
rahmanCorrelationsMotionAtoms1964}, MD simulations have
evolved drastically, benefiting from the steady increase in computing power and from
efficient algorithms available in many open-source simulation packages, which make
simulations of millions of atoms possible today.

With the advancing role of computational approaches, the corresponding scientific
findings and published papers are increasingly dependent on the algorithms and
software that underpin the reported research\cite{horsfallResearchSoftwareEngineering2023}.
To ensure scientific quality, the FAIR (findability, accessibility,
interoperability, and reusability) guiding principles have been established
\cite{wilkinsonFAIRGuidingPrinciples2016}, which aim to enhance the reusability and
reproducibility of scientific data.
According to these principles, reproducibility requires not only transparent simulation
software but also transparent and interoperable methods for the analysis of the
simulation data.
While open-source simulation codes and FAIR workflows for data are
nowadays well established, the majority of simulation workflows, including the
post-processing analysis, remain poorly documented and typically unavailable,
involving ad hoc scripts and manual steps\cite{huntSim2LsFAIRSimulation2022}.

At the same time, considerable effort has been invested in developing analysis
tools that are both robust and reproducible. There exists a large
variety of libraries that address the need for manipulating raw simulation data and
calculating observables, such as MDAnalysis\cite{michaud-agrawalMDAnalysisToolkitAnalysis2011, gowersMDAnalysisPythonPackage2016},
MDTraj\cite{mcgibbonMDTrajModernOpen2015}, LOOS\cite{romoLightweightObjectOriented2014}, PyTraj/cpptraj
\cite{roePTRAJCPPTRAJSoftware2013, nguyenPYTRAJInteractiveData2016}, or chemfiles
\cite{frauxChemfilesChemfilesVersion2021}, each with its own advantages and drawbacks
inherent to its implementation strategy. Furthermore, the Visual
Molecular Dynamics package (VMD)\cite{humphreyVMDVisualMolecular1996} offers a rich
infrastructure of plugins, e.g., for density profiles\cite{giorginoComputing1DAtomic2014} or
radial distribution functions (RDFs)\cite{levineFastAnalysisMolecular2011}.
Complementary tools include AMEP\cite{hechtAMEPActiveMatter2025} for active and continuum matter
analyses, TRAVIS\cite{brehmTRAVISFreeAnalyzer2020} with planar density and
RDF capabilities, 2Danalysis\cite{ramirez2DanalysisToolboxAnalysis2025} for membrane and biopolymer
projections, DynoPore\cite{kunigalvijayashankarDynoPorePackageAnalyze2026} for
confined-geometry densities and dynamics, MDSuite\cite{toveyMDSuiteComprehensivePostProcessing2023} for
tensor-accelerated post-processing, and PoreAna\cite{krausPoreAna2024} for
pore-resolved density and dipole order profiles.
While these tools offer solid analysis implementations, they typically do not provide
a unified treatment of different geometries. Moreover, seemingly simple analyses, such
as the calculation of linear density profiles, are often implemented in ad hoc scripts
without rigorous validation or continuous testing.
There are also more challenging analysis tasks, which we discuss below. For some of
these, dedicated packages already exist, such as
LiPyphilic\cite{smithLiPyphilicPythonToolkit2021} for membrane analysis, Pytim
\cite{segaPytimPythonPackage2018} for analyzing instantaneous interfaces, or taurenmd
\cite{teixeiraTaurenmdCommandLineInterface2020} for general structural properties.

Even though these packages already cover a wide range of applications, there is still a
need for further post-processing analysis tools. For instance, the implementation of
dielectric permittivity profiles is far from trivial and has already led to controversies in the
community\cite{zhuAnomalousDielectricBehavior2012, gekleCommentAnomalousDielectric2013, satoHydrophobicSurfaceEnhances2018,
locheCommentHydrophobicSurface2019}. Additionally, most of the mentioned approaches do not focus on
interfacial or confined systems of different geometries, whose analysis frequently
requires profiles of molecular properties, such as orientations, velocities, or
temperatures, or pair distribution functions (PDFs) in one or two dimensions.

Here, we present MAICoS, an object-oriented Python package for analyzing MD simulations
of interfacial and confined systems. MAICoS is built on top of, and extends,
the MDAnalysis
library\cite{michaud-agrawalMDAnalysisToolkitAnalysis2011, gowersMDAnalysisPythonPackage2016}, which provides the backend for reading
different trajectory formats and elementary infrastructure. All algorithms make use
of the efficient numerical libraries wrapped by
NumPy\cite{harrisArrayProgrammingNumPy2020} and SciPy\cite{virtanenSciPyFundamentalAlgorithms2020}, which take advantage
of the SIMD architecture of modern processors.
Analyses can be performed from the Python interpreter as well as from the
command line.
The command-line interface allows quick day-to-day analysis of simulations, while
the Python interface offers high flexibility in post-processing the data and
allows for consistent workflows, for example in
Jupyter\cite{kluyverJupyterNotebooksPublishing2016} notebooks.
All analysis modules are tested in a continuous integration (CI)
pipeline\cite{vasilescuQualityProductivityOutcomes2015}, including tests against
systems with analytically known results.
The extensive online
documentation\cite{maicosdeveloperteamMAICoSMolecularAnalysis2026} not only provides all relevant details
of the user interface but also gives further explanations and commented
examples.
As should be standard for reproducible data analysis, the full stack employed in this
manuscript, from the simulation input and data processing up to the publication-ready
figures, is openly available\cite{stoossDataMAICoSToolkit2026}.

The user interface has been designed to be intuitive and straightforward and is based
on that of MDAnalysis. MAICoS is therefore easy to use for those who
are already familiar with this popular package, and new users can
get started quickly.
MAICoS assists the user by providing sensible default values for common
scenarios, while all parameters remain adjustable.
Being part of the MDAnalysis
ecosystem\cite{alibayMDAKitsFrameworkFAIRCompliant2023},
MAICoS benefits from robust and well-tested
functionality, while adding features that are not part of the
core analysis classes of MDAnalysis, such as statistical error estimates, a check for
time correlations between frames, and on-the-fly output.
The architecture of MAICoS is highly modular, yet
simple and easy to read, with a shallow class hierarchy. It provides basic
geometric routines for planar, cylindrical, and spherical interfaces with complementary
profiling and weighting functions that allow for fast and flexible implementation of new
applications. MAICoS serves as a continuously growing hub of routines, where new analysis
modules can be built on the base classes and shared with the
community.

In \cref{sec:methods}, we present the foundations of MAICoS and provide
an overview of the currently available analysis modules. Then, in
\cref{sec:application}, we study several confined water systems in
planar, cylindrical, and spherical geometry as examples. 
\Cref{sec:conclusion} concludes with a perspective on possible future extensions.

\section{Methods}
\label{sec:methods}

\subsection{Design principles}\label{sec:design-principles}

\begin{figure*}
  \includegraphics[width=17cm]{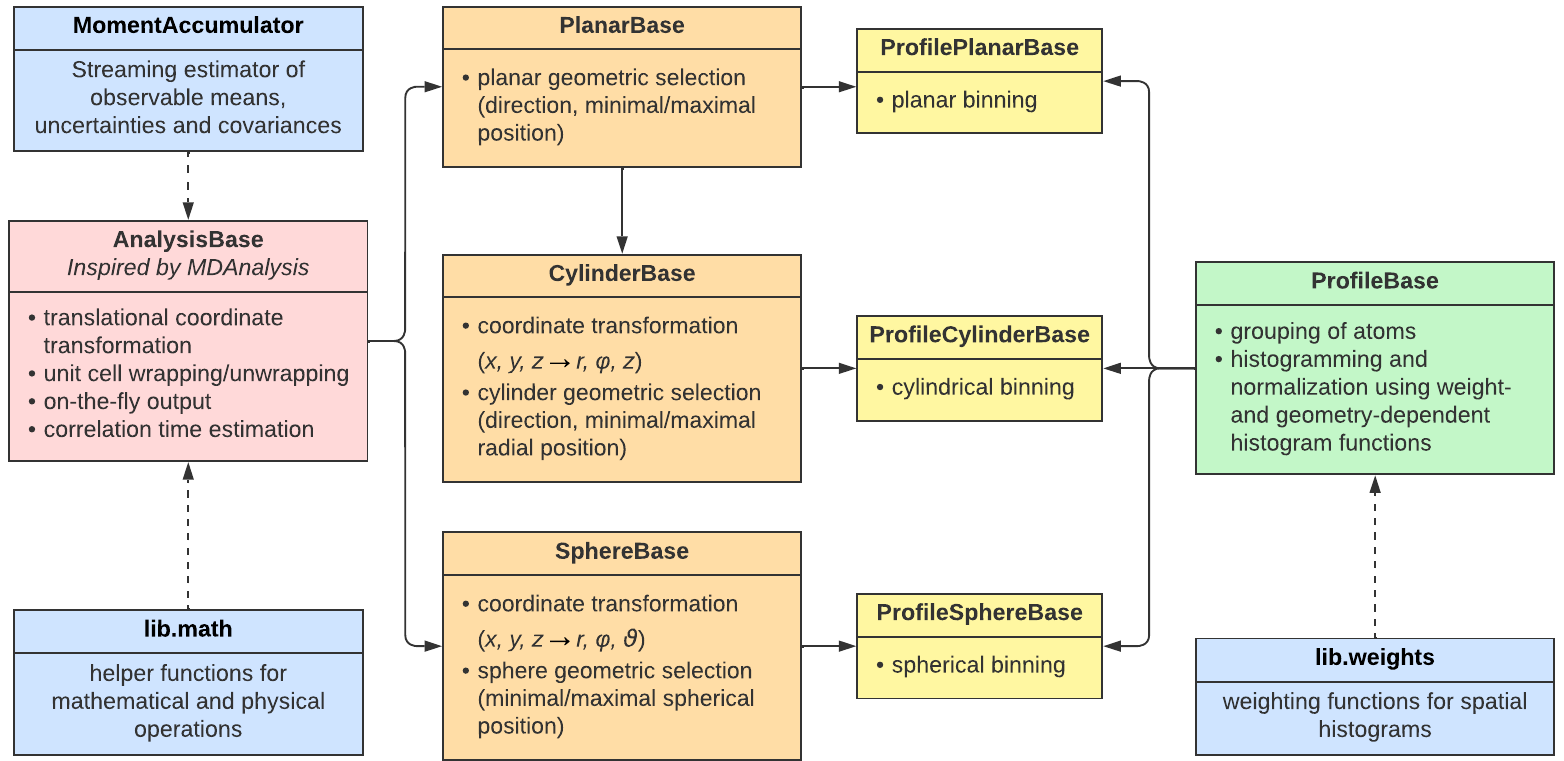}
  \caption{\label{fig:maicos-design}
    Class inheritance diagram of the MAICoS core. \texttt{AnalysisBase} (red) is the
    base of the geometry classes (orange) \texttt{PlanarBase} and \texttt{SphereBase},
    and \texttt{CylinderBase} derives from \texttt{PlanarBase}; each
    \texttt{Profile(\dots)Base} class (yellow) combines one of them with
    \texttt{ProfileBase} (green). Solid arrows point from a base class to the class
    derived from it, dashed arrows point from a
    helper to the class that uses it. Observables are accumulated by the
    \texttt{MomentAccumulator}; \texttt{lib.math} and \texttt{lib.weights} provide
    mathematical helper and weighting functions (helpers in blue).
    }
\end{figure*}

MAICoS analysis modules are built on top of stacked core classes, as illustrated by the
class inheritance diagram in \cref{fig:maicos-design}. For spatially resolved analysis,
these are split into the most common geometries. Each subclass inherits and provides
general and geometry-specific methods and attributes. The foundation of all these
classes is MAICoS' \texttt{AnalysisBase}, which inherits from and extends the
\texttt{AnalysisBase} class of MDAnalysis. It takes care of the general
aspects of each analysis, which are discussed in detail below:

\textbf{Atom selection.} MAICoS builds on top of the MDAnalysis \texttt{Universe} and
atom selection system; therefore, all analysis modules work on selected subsets of the
whole simulation. This allows investigating different components individually,
for example splitting the contributions of solvent and solute to a single observable.
Moreover, several analyses of the same trajectory, e.g., for different atom selections
or different observables, can be combined in an \texttt{AnalysisCollection}, which runs
all of them within a single pass over the trajectory. This reduces I/O load and speeds
up the analysis.

\textbf{Translational coordinate transformations and unit cell wrapping.} MAICoS places
the coordinate origin of every analysis at the center of the simulation cell.
Optionally, a reference structure, denoted by \texttt{refgroup}, can be given, whose
center of mass (com) is translated to this origin in each frame of the analysis.
Since some analyses require whole molecules (e.g., the dielectric ones), molecules can be
unwrapped before this translation. All coordinates are then wrapped into the primary
unit cell, either atom by atom or, to keep molecules whole, molecule by molecule.
This centering makes it possible to investigate systems that
translate over time, such as soft interfaces or moving
molecules. However, users are not forced to give a \texttt{refgroup}. If no such
reference structure is given, MAICoS takes the frame-specific center of the simulation
cell as the origin.
User-provided ranges for spatial analysis are always relative to this
origin and not in absolute box coordinates. For example, a planar analysis
with $z_\mathrm{max} = 0$ considers only atoms below the com of the \texttt{refgroup},
whereas additionally setting $z_\mathrm{min} = -2\,\text{Å}$ restricts it to a
$2\,\text{Å}$ slab.

\textbf{Trajectory iteration.} Following the structure provided by MDAnalysis, each
module implements an initialization, a prepare, a single frame, and a conclude method. \texttt{AnalysisBase} then runs the analysis
by calling these methods throughout the MD trajectory. Users can specify the first and last
frame as well as a step size, or analyze only selected frames.

\textbf{Observable management and error estimation.} In each frame, a module stores
its observables, either scalars or arrays such as profiles, by name in a container
of \texttt{AnalysisBase}. A \texttt{MomentAccumulator} merges
them into running means and variances using Welford's online
algorithm\cite{welfordNoteMethodCalculating1962}. No per-frame
data are stored, so memory usage does not grow with the length of the trajectory.
Many results, such as the dielectric profiles of \cref{eq:fluct_diss_par} below, are functions
of several averages computed from the same configurations, whose errors are correlated.
Modules can therefore request the covariance between pairs of observables, which MAICoS
then includes when propagating errors, as detailed in \cref{si-sec:observables} of the
supplementary material.

\textbf{Correlation time estimation.} The standard errors obtained from the
\texttt{MomentAccumulator} and their propagation assume that successive
frames are uncorrelated, which users cannot always guarantee. MAICoS therefore estimates
the integrated autocorrelation time $\tau$\cite{choderaUseWeightedHistogram2007} of a representative
observable, choosing the summation window with Sokal's automatic windowing
method\cite{sokalMonteCarloMethods1997}. If $\tau$ exceeds half the interval between analyzed
frames, MAICoS warns the user and suggests increasing the step size by a factor of
$\lceil 1 + 2\tau \rceil$; the reported errors themselves are not corrected. Users are
also warned if the trajectory is too short for a reliable estimate. For the dielectric
modules, the representative observable is the total dipole moment: its in-plane
magnitude for planar, its axial component for cylindrical, and its radial component for
spherical geometries. For profiles, it is chosen as the central bin, i.e., the middle bin for
planar and the innermost bin for cylindrical or spherical profiles. The PDF modules
(\cref{sec:pdf}) do not estimate a correlation time.

\textbf{On-the-fly output.} MAICoS can update the analysis results while an
analysis is running. This is particularly useful for long
trajectories, as it allows users to check the analysis parameters
before a run has finished.

\textbf{Modular architecture and CLI.}
MAICoS provides a hierarchical command-line interface, where \texttt{maicos} is the main entry point
and the individual modules are available as subcommands, for example:
\begin{verbatim}
   maicos densityplanar
\end{verbatim}
calls the module for calculating a planar density profile. From within Python
scripts, the API is very similar:
\begin{verbatim}
   maicos.DensityPlanar
\end{verbatim}
creates an object for calculating a planar density profile. MAICoS version 0.13.2,
which was used for this work, provides fourteen analysis modules, most of which are demonstrated in \cref{sec:application}.

\subsection{Spatially resolved analysis}

Density functions, such as number or mass densities, are one possible choice of
observables that can be derived from simulation trajectories. For planar systems, like
biological membranes, it is convenient to project the local density onto the plane normal
to obtain one-dimensional profiles. A similar approach can be applied to cylindrical [with
projections onto the radial (\(r\)) or axial (\(z\)) axis] or
spherical (radial axis) systems. In fact, this approach is not limited to density
profiles (for which the number of particles per volume is aggregated), but can be
generalized to any weighting function. This spatially resolved aggregation
of weights is the cornerstone of MAICoS' analysis of interfacial and confined systems.

Based on the \texttt{AnalysisBase}, MAICoS provides intermediate core classes for the
three fundamental geometries, namely \texttt{PlanarBase}, \texttt{CylinderBase}, and
\texttt{SphereBase} (see \cref{fig:maicos-design}). These classes perform the coordinate transformation (i.e.,
from the typically Cartesian simulation coordinates to those of the desired symmetry), restrict the analysis
to the relevant range of the simulation domain ($z_\mathrm{min/max}$ or
$r_\mathrm{min/max}$), and set the spatial resolution ($\Delta z$ or $\Delta r$) of
the analysis. A design principle of MAICoS for spatial analysis is that the user
provides the spatial resolution via the \texttt{bin\_width} parameter rather than a
total number of bins. This way, an analysis is easily transferable to systems of
different size without additional considerations about the spatial resolution.

By combining the three geometric base classes with the \texttt{ProfileBase} class, MAICoS
provides three corresponding high-level classes: \texttt{ProfilePlanarBase}, \texttt{ProfileCylinderBase}, and
\texttt{ProfileSphereBase}. When developing a new analysis class based on one of these
three classes, only a single \texttt{weight} function has to be provided. MAICoS ships
with a set of common weighting functions (\texttt{lib.weights}), which can easily be
extended to create custom analysis modules as shown in the online
documentation \cite{maicosdeveloperteamMAICoSMolecularAnalysis2026}.
For instance, using the atomic mass as the weight yields mass density
profiles, as implemented e.g.\ in \texttt{DensityPlanar}; atomic or molecular velocities yield
velocity profiles, as implemented in \texttt{VelocityPlanar}; and dipole
orientations yield orientation profiles, as implemented e.g.\ in
\texttt{DiporderPlanar}. Corresponding modules also exist for the other geometries.

\subsection{Dielectric profiles}
Dielectric profiles have emerged as a well-defined concept describing the linear
response of nanoconfined fluids to external electric
fields\cite{sternCalculationDielectricPermittivity2003,schlaichWaterDielectricEffects2016,bonthuisProfileStaticPermittivity2012}. 
MAICoS provides analysis modules that calculate the dielectric profile for
planar, cylindrical, and spherical geometries.

The spatially resolved dielectric profiles are derived from the general linear
response relation \cite{starkStaticDielectricPermittivity2026}
\begin{equation}
  \label{eq:lin_res_dielectric}
  \Delta \vec{D} (\vec{r}) = \varepsilon_0 \int _{V} \varepsilon
  (\vec{r}, \vec{r}^{\,\prime}) \Delta \vec{E}(\vec{r}^{\,\prime})\,\mathrm{d}^3 r',
\end{equation}
which relates the response $\Delta \vec{D}(\vec{r})$ of the displacement field to a
perturbation $\Delta \vec{E}(\vec{r}^{\,\prime})$ in the electric field throughout the system
volume $V$. In this context, $\varepsilon(\vec{r}, \vec{r}^{\,\prime})$ is the dielectric tensor describing the
response that is generally expected to be anisotropic and nonlocal for
confined fluids at the nanoscale\cite{kornyshevNonlocalDielectricSaturation1997}.

As has been shown extensively in the literature, the above relation can be simplified if
symmetries are present in the system. For instance, in planar geometry,
\cref{eq:lin_res_dielectric} is entirely characterized by $\varepsilon_\perp^{-1} (z)$ and 
$\varepsilon_\parallel (z)$\cite{starkStaticDielectricPermittivity2026}, which are
defined by
\begin{equation}
  \label{eq:parallel_eps}
  \varepsilon_\parallel (z) := \int_V \varepsilon_\parallel (z,
  \vec{r}^{\,\prime})\,\mathrm{d}^3 r' = \frac{D_\parallel (z)}{\varepsilon_0 E_\parallel},
\end{equation}
as well as
\begin{equation}
  \label{eq:perp_eps_inv}
  \varepsilon_\perp^{-1} (z) := \int_V \varepsilon_\perp^{-1} (z,
  \vec{r}^{\,\prime})\,\mathrm{d}^3 r' = \frac{\varepsilon_0 E_\perp (z)}{D_\perp}.
\end{equation}
These relations are exact given translational invariance in the in-plane
directions, $\nabla \times \vec{E} = 0$, and in the absence of free charges (i.e.,
ions), $\nabla \cdot \vec{D} = 0$.
Here, $\parallel$ ($\perp$) refer to the components of the field that are
parallel (perpendicular) to the planar confinement (we assume that the $z$-axis is
aligned with the direction perpendicular to the confining planar walls). These
dielectric profiles fully capture the nonlocal, anisotropic response of fluids in
planar confinement. 
Analogous relations, illustrated below, hold for cylindrical confinement, yielding the axial and inverse
radial dielectric profiles\cite{locheGiantAxialDielectric2019}, as well as for
spherical confinement, where the inverse radial dielectric profile
contains the full information\cite{schaafDielectricResponseWater2015}.

The standard way of calculating dielectric profiles in MAICoS follows from the
fluctuation--dissipation theorem, which allows for the calculation of dielectric
profiles without the need for explicit perturbing fields in simulations
(examples of the latter are provided in the
documentation)\cite{starkStaticDielectricPermittivity2026}.
As has been shown in Refs.~\citenum{sternCalculationDielectricPermittivity2003} and
\citenum{bonthuisProfileStaticPermittivity2012},
\begin{equation}
  \label{eq:fluct_diss_par}
  \varepsilon_\parallel (z) = 1 + \frac{c_\parallel (z)}{\varepsilon_0 k _{\text{B}}T }
  \qquad \text{and}
  \qquad \varepsilon_\perp^{-1} (z) = 1 - \frac{c_\perp (z)}{\varepsilon_0 k
  _{\text{B}}T},
\end{equation}
with $c_\alpha = \expval{m_\alpha (z) M_\alpha} - \expval{m_\alpha(z)}\expval{M_\alpha}$
being the covariance of the polarization density profile $m_\alpha (z)$ and the system dipole
$M_\alpha$ in the perpendicular ($\alpha = \perp$) or parallel ($\alpha =
\parallel$) direction. The form given above for $\varepsilon_\perp^{-1} (z)$ is exact for two-dimensionally
periodic systems, i.e., simulations that are periodic in the lateral but not in the
perpendicular direction\cite{starkStaticDielectricPermittivity2026}. However, for
simulations with three-dimensional periodicity (i.e., an infinite stack of
planar systems), \cref{eq:fluct_diss_par} needs to be
modified\cite{schlaichWaterDielectricEffects2016}:
\begin{equation}
  \label{eq:fluct_diss_per}
  \varepsilon_\perp^{-1} (z) = 1 - \frac{c_\perp (z)}{\varepsilon_0 k
  _{\text{B}}T + C_\perp/V},
\end{equation}
where $C_\perp = A \int c_\perp (z')\,\mathrm{d}z'$ is the variance of the total
system dipole moment and $V$
the volume of a single simulation cell.

The calculation of the covariance terms appearing in
\cref{eq:fluct_diss_par,eq:fluct_diss_per} is conveniently performed by the
\texttt{MomentAccumulator} (\cref{fig:maicos-design}), which also
yields error estimates for composite
observables such as the dielectric profiles.
The main practical difficulty in determining dielectric profiles
from simulation trajectories lies
in the correct calculation of $m_\alpha(z)$. As Bonthuis et
al.\cite{bonthuisProfileStaticPermittivity2012} have shown,
\begin{equation}
  \label{eq:m_perp}
  m_\perp(z) = - \int_{-L/2}^z \rho_q (z')\,\mathrm{d}z',
\end{equation}
where $\rho_q (z)$ is the instantaneous (per-frame) charge density along the $z$-axis
and $L$ is the length of the simulation box in the $z$ direction.

The calculation of $m_\parallel (z)$, on the other hand, is slightly more involved.
MAICoS uses the method of \enquote{virtual cuts}, first proposed
in Ref.~\citenum{bonthuisProfileStaticPermittivity2012}, where the system is cut along a
number of planes
parallel to the $z$-axis. Each of these virtual cuts
divides the system into two parts. Any nonzero charge in these
parts must be due to molecules that are cut by the plane, i.e., due to a surface charge
$\sigma_\parallel (z)$, and we can associate\cite{bonthuisProfileStaticPermittivity2012}
\begin{equation}
  \label{eq:m_par}
  m_\parallel (z) = \mp \sigma_\parallel (z),
\end{equation}
where the sign depends on which subsystem we count the charge in. To make full use
of the information available in the trajectory, MAICoS performs a large number of
such cuts across both the $x$- and
$y$-axes and averages the results.
Furthermore, molecules must be cut only by the virtual plane and not by the periodic
boundaries, which requires careful attention to the periodic boundary conditions of the
simulation\cite{starkStaticDielectricPermittivity2026}. A molecule that is broken across
a periodic boundary spans the whole box, so that every virtual plane between its
fragments cuts it and adds a spurious surface charge, while its apparent dipole moment,
of the order of the box length, corrupts the total dipole moment. MAICoS therefore
makes all molecules whole via MDAnalysis before the cuts are evaluated, which ensures
that \cref{eq:m_par} holds.
Analogous expressions for dielectric profiles in cylindrical
and spherical geometries\cite{locheGiantAxialDielectric2019,schaafDielectricResponseWater2015},
introduced below, are implemented in \texttt{DielectricCylinder} and
\texttt{DielectricSphere}.

\subsection{Pair distribution functions}\label{sec:pdf}

The PDF describes the spatial correlation between atoms. It
provides insight into the microstructure, the formation of clusters, and the positions of
neighboring particles. In homogeneous and isotropic (bulk) systems, the PDF reduces to
the well-known RDF as $g(\vec{r})=p(\vec{r})/\rho^\text{(bulk)}$, where
$\rho^\text{(bulk)}$ denotes the bulk number density.
Here, we present the two-dimensional (planar) PDF $p_\text{2D}(r)$, which
restricts the distribution to particles lying at distance $r$ in the same
plane perpendicular to the $z$-axis.
We also present the one-dimensional (angular and axial) PDFs
$p_\text{1D}(\phi)$ and $p_\text{1D}(z)$,
where the distribution is restricted to particles lying on the same cylinder and, in
addition, at the same axial position (angular PDF) or at the same angular position, i.e.,
on a line parallel to the cylinder axis (axial PDF).
The two-dimensional PDF is calculated as
\begin{equation}
  \label{eq:rdfplanar}
  p_{\text{2D}}(r) = \left \langle \frac{1}{N_{A}} \sum_{i}^{N_{A}}
  \frac{1}{2 \pi r}
  \sum_{j}^{N_{B}} \delta(r - r_{ij}) \delta(z_{ij})
  \right \rangle,
\end{equation}
where the angle brackets $\langle\cdot\rangle$ denote the ensemble average,
and the sums run over
all particles $i$ and $j$ in group $A$ and group $B$, respectively, with $N_{A}$
the number of particles of group $A$ in the slab. $r_{ij}$ is the
in-plane distance between particle $i$ and particle $j$, and $z_{ij} = z_i - z_j$ is the
distance in the $z$ direction. This definition gives the average probability density of $B$
particles in the plane of particle $i$ of group $A$ as a function of their
lateral distance $r$.

Similarly, the one-dimensional PDFs on the cylinder of radius $r$ are calculated as
\begin{equation}
  \label{eq:rdfcylinder}
  \begin{split}
    p_{\text{1D}}(\phi; r) & = \left \langle \frac{1}{2 r N_{A}} \sum_{i}^{N_{A}}
    \sum_{j}^{N_{B}} \delta(\phi - |\phi_{ij}|) \delta(\Delta r_{ij}) \delta(z_{ij})
    \right \rangle,                                                      \\
    p_{\text{1D}}(z; r)    & = \left \langle \frac{1}{2 r N_{A}} \sum_{i}^{N_{A}}
    \sum_{j}^{N_{B}} \delta(z - |z_{ij}|) \delta(\Delta r_{ij}) \delta(\phi_{ij})
    \right \rangle,
  \end{split}
\end{equation}
where the sum over $i$ runs over the $N_A$ particles of group $A$ in a thin radial
slice centered at $r$, $\Delta r_{ij} = r_i - r_j$ is the difference of the radial
coordinates, $\phi_{ij}$ the angular distance, and $z_{ij}$ the axial distance between
particle $i$ and particle $j$.
The factor $1/2$ accounts for counting $B$ particles on both sides ($\pm\phi$ or $\pm
z$) of particle $i$. The factor $1/r$ is the Jacobian of the cylindrical coordinates,
which converts the angular $\delta$ function into one of arc length on the cylinder
through particle $i$, so that both PDFs are number probability densities. Strictly, this
Jacobian is $1/r_i$; for a thin slice, the radius $r_i$ of each particle is replaced by
the slice center $r$. For brevity, we write $p_\text{1D}(\phi)$ and $p_\text{1D}(z)$ when
the slice is clear from the context.
For a detailed derivation and discretization for implementation, see
\cref{si-sec:pdf-derivation} of the supplementary material.
The PDF profiles are readily available through \texttt{PDFPlanar} and
\texttt{PDFCylinder}, and can be used for systems with inhomogeneous density profiles in
the $z$ and $r$ directions, respectively.
As defined in \cref{eq:rdfplanar,eq:rdfcylinder}, the PDFs are number densities. To
obtain dimensionless PDFs that approach unity at large distances, they have to be
normalized by a reference density. \texttt{PDFCylinder} optionally uses the density of
$B$ in the cylindrical shell, whereas for \texttt{PDFPlanar} the density in the plane
is not known a priori and has to be chosen by the user.

\section{Applications}\label{sec:application}

We now apply the MAICoS modules to several systems to demonstrate their capabilities.
In \crefrange{sec:application-planar}{sec:application-sphere}, we investigate
three confined aqueous systems of different geometries with the
corresponding spatially resolved analyses.
Specifically, we consider mass density, orientation, and dielectric profiles of water
confined between planar lipid bilayers, in a cylindrical carbon nanotube, and in a
spherical droplet in oil; velocity profiles for the sheared bilayer and the nanotube
flow; and charge density and electrostatic potential profiles for the droplet. In
\cref{sec:application-pdf-planar,sec:application-pdf-cylinder}, we then
calculate planar and cylindrical PDFs for water between planar graphene sheets
and in cylindrical carbon nanotubes.

\subsection{Planar lipid bilayers}\label{sec:application-planar}
\begin{figure*}
  \includegraphics{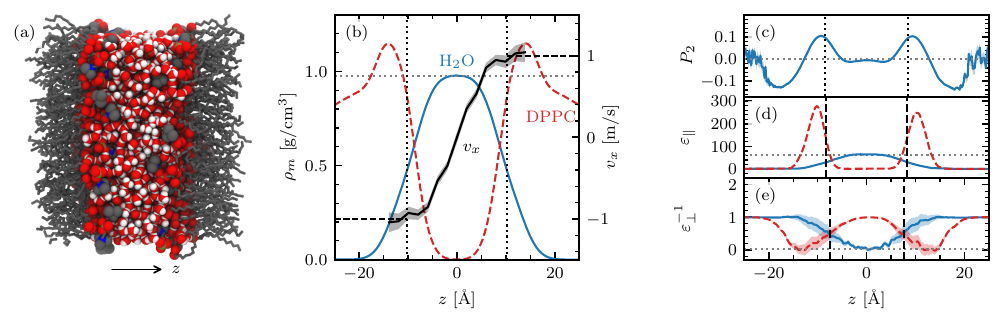}
  \caption{\label{fig:water-lipid-membrane}
    (a)~Snapshot of the equilibrium simulation of a single hydrated DPPC
    bilayer, with the membrane normal \(z\) along the horizontal. Water is shown as
    spheres (O red, H white), DPPC as gray sticks, with the headgroup atoms as spheres
    (N blue, P tan, O red, C gray).
    (b)~Mass density
    profiles \(\rho_m\) of DPPC and water as a function of \(z\); the dotted horizontal
    line marks the bulk density of SPC/E water at \(330\,\mathrm{K}\). The black line
    shows the velocity profile \(v_x\) of water (right axis) obtained from separate
    nonequilibrium simulations of a doubled system, in which two bilayers are sheared
    against each other, averaged over both water slabs in \(2\,\text{Å}\) wide bins.
    The dashed horizontal lines mark the nominal bilayer velocities of
    \(\pm 1\,\mathrm{m\,s^{-1}}\), i.e., half their relative velocity.
    All other profiles are obtained from the single-bilayer system shown in (a) and
    use bins of width \(0.25\,\text{Å}\).
    (c)~Orientational order parameter \(P_2\) of the water dipole with
    respect to the \(z\)-axis. The dotted horizontal line marks the isotropic value.
    (d)~Parallel dielectric profiles \(\varepsilon_\parallel\) of DPPC and
    water. (e)~Inverse perpendicular dielectric profiles
    \(\varepsilon^{-1}_\perp\) of DPPC and water. The dotted horizontal lines in
    (d) and (e) mark the bulk values \(63.4\) and \(1/63.4\) of SPC/E water at
    \(330\,\mathrm{K}\) (\cref{si-sec:details-bulk} of the supplementary material).
    In (b)--(e), water is shown as solid blue and DPPC as dashed red lines, and each
    panel shows the dividing surface for its corresponding profiles: the dotted vertical
    lines in panels (b) and (c) mark the Gibbs dividing surface (GDS) of the
    water slab, while the dashed lines in panels (d) and (e) mark the
    parallel and perpendicular dielectric dividing surfaces (DDSs), respectively.
    The shaded bands show the standard errors of the mean per bin
    (\cref{si-sec:errors-applications}); where they are not visible, they are smaller
    than the line width.}

\end{figure*}

\noindent In recent years, MAICoS has been used to analyze several planar
systems containing water and other small molecules at a variety of
interfaces\cite{schlaichWaterDielectricEffects2016, wolde-kidanInterplayInterfacialViscosity2021,locheUniversalNonuniversalAspects2020,
wolde-kidanInfluencePolarCoSolutes2019, locheCommentHydrophobicSurface2019, gonellaWaterChargedInterfaces2021, locheEffectsSurfaceRigidity2022,
starkStaticDielectricPermittivity2026}.
We now use a previously investigated system \cite{kowalikHydrationRepulsionDifference2017} consisting
of water confined by 1,2-dipalmitoylphosphatidylcholine (DPPC) bilayers.
Phosphatidylcholine lipids are the main component of cellular membranes and are
therefore widely studied experimentally and theoretically\cite{vanmeerMembraneLipidsWhere2008}. We
performed two separate sets of simulations with the GROMACS molecular dynamics
code\cite{abrahamGROMACSHighPerformance2015}. The equilibrium properties are obtained from a system
containing a single bilayer of \(128\) DPPC molecules hydrated by \(2560\) water
molecules. Owing to the periodic boundary conditions, the water forms a slab between the
bilayer and its periodic image along the membrane normal \(z\); see
\cref{fig:water-lipid-membrane}(a) for a simulation snapshot. To induce a shear flow,
two bilayers are required that can move relative to each other. We therefore doubled
this system along \(z\), which yields two bilayers separated by two water slabs, and
pulled the bilayers along the \(x\) direction with equal and opposite constant forces
\(\pm F\) acting on their centers of mass, which drives a Couette flow in the water
between them. The force \(F\) was chosen such that the two bilayers move relative to
each other with a velocity of \(2\,\mathrm{m\,s^{-1}}\).
Both systems were simulated under \(NVT\) conditions at $330\,\mathrm{K}$ after
equilibration in the \(NpT\) ensemble at \(p =1\,\mathrm{bar}\) with semi-isotropic
pressure coupling. This temperature lies \(16\,\mathrm{K}\) above the main phase
transition of DPPC at \(314\,\mathrm{K}\)\cite{koynovaPhasesPhaseTransitions1998}, i.e.,
well inside the fluid phase of the bilayer.
All simulation details are given in
\cref{si-sec:details-membrane} of the supplementary material.

First, we apply the \texttt{DensityPlanar} module to the single-bilayer system to extract
one-dimensional mass density profiles \(\rho_m\) for both water (solid blue) and the
membrane (dashed red) along the \(z\)-axis, as shown in \cref{fig:water-lipid-membrane}(b).
The profiles \(\rho_m\) vary gradually across a broad interfacial region, which is
typical for a soft interface. The water mass
density changes monotonically and approaches the bulk value in the center of the
water slab at \(z=0\).
To locate the water--membrane interface, we employ the Gibbs dividing surface
(GDS), which replaces the smooth water density profile by a step profile of bulk
density \(\rho^\text{(bulk)}\) that contains
the same number of water molecules. For the water slab centered at \(z=0\), the GDS is located at
\(z = \pm L_\text{w}/2\), with the water slab thickness
\begin{equation}
  L_\text{w} = \frac{1}{\rho^\text{(bulk)}} \int_{-L_z/2}^{L_z/2} \rho^\text{w}(z)\,\mathrm{d}z
  = \frac{N_\text{w}}{A\, \rho^\text{(bulk)}},
  \label{eq:gds}
\end{equation}
where \(\rho^\text{w}\) is the number density profile of the water molecules, \(L_z\) the box length
along \(z\), \(N_\text{w}\) the number of water molecules, \(A\) the lateral area of the
simulation box, and \(\rho^\text{(bulk)}\) the bulk number density of water.
As the bulk reference, we use SPC/E water simulated at the same temperature and pressure
(\(330\,\mathrm{K}\), \(1\,\mathrm{bar}\)), with \(\rho^\text{(bulk)} = 0.03264\,\text{Å}^{-3}\) (see
\cref{si-sec:details-bulk} of the supplementary material).
The GDS is shown as dotted vertical lines in
Figs.~\ref{fig:water-lipid-membrane}(b) and \ref{fig:water-lipid-membrane}(c).

For the sheared two-bilayer system, we show the velocity profile of the water,
calculated with \texttt{VelocityPlanar}, as a black line in
\cref{fig:water-lipid-membrane}(b). Since the instantaneous velocities are dominated by
thermal motion, we average over both water slabs and use the symmetry of the Couette
flow: \texttt{VelocityPlanar} antisymmetrizes the profile with respect to the slab center
when requested.
The water molecules located within the DPPC
layers move with the same velocity as the adjacent bilayer.
In the middle, the water velocity gradient is constant, as expected for
Couette flow, $\partial_z v_x(z) \propto F/(A \eta)$, where $\eta$ is the
bulk shear viscosity.
Close to the interface, this relation no longer holds owing to interfacial
viscous and surface friction effects
\cite{schlaichHydrationFrictionNanoconfinement2017,
carlsonSubnanometerInterfacialHydrodynamics}.

In \cref{fig:water-lipid-membrane}(c), we show the orientational order parameter
\(P_2 = \langle 3\cos^2\theta - 1 \rangle / 2\), i.e., the average of the second
Legendre polynomial of \(\cos\theta\), where \(\theta\) is the angle between the
water dipole and the \(z\)-axis, computed with \texttt{DiporderPlanar}. Close to the
GDS, \(P_2\) exceeds the isotropic value of zero, indicating that the water
dipoles preferentially align along the membrane normal.

In Figs.~\ref{fig:water-lipid-membrane}(d) and \ref{fig:water-lipid-membrane}(e),
we apply the \texttt{DielectricPlanar} module and
show the parallel \(\varepsilon_\parallel\) and inverse perpendicular
\(\varepsilon_\perp^{-1}\) dielectric profiles that are obtained from polarization
density fluctuations.
The parallel profile \(\varepsilon_\parallel\) of water is smooth and roughly
proportional to the water density \(\rho_m\).
In the center of the slab (\(|z| < 3\)\,Å), \(\varepsilon_\parallel = 64.5 \pm 0.3\) is close to the
bulk value \(\varepsilon^\text{(bulk)} = 63.4 \pm 0.4\) of SPC/E water at the same
temperature and pressure (\cref{si-sec:details-bulk}).
Importantly, the fluctuations of the polar lipid headgroups contribute
significantly to the dielectric response, as previously observed
\cite{schlaichWaterDielectricEffects2016}.
The slight asymmetry in the profile can be attributed to asymmetries in the
lipid headgroup configuration between the two leaflets of the bilayer that persist
over the full simulation time.
In the center of the slab, the inverse perpendicular profile of water in
\cref{fig:water-lipid-membrane}(e) is small, \(\varepsilon_\perp^{-1} \approx 0.06\) for
\(|z| < 3\)\,Å, but it does not reach the bulk value
\(1/\varepsilon^\text{(bulk)} \approx 0.016\). Toward the interfaces, the inverse
perpendicular profiles deviate from the bulk value already well inside the water slab,
and the profile of the membrane crosses zero. Such zero crossings indicate singularities in
\(\varepsilon_\perp(z)\) and spatial regions with a negative dielectric response. They
give rise to local minima in the electrostatic potential, which underpin interfacial
phenomena such as dielectric overscreening\cite{bonthuisProfileStaticPermittivity2012,
kornyshevNonlocalDielectricSaturation1997, gonellaWaterChargedInterfaces2021,
starkStaticDielectricPermittivity2026}.

Since the dielectric profiles vary on molecular length scales, it is useful to
coarse-grain them, in analogy to the GDS, into step profiles of bulk permittivity
\(\varepsilon^\text{(bulk)}\) and effective width
\(L_\alpha^\text{eff}\)\cite{schlaichWaterDielectricEffects2016,
starkStaticDielectricPermittivity2026}. As the electric field parallel to the interface
and the displacement field perpendicular to it are constant, the step profiles must
reproduce the integrated parallel displacement field and the perpendicular electrostatic
potential drop, respectively. This yields
\begin{align}
  L_\parallel^\text{eff} &= \frac{\int_{-L_z/2}^{L_z/2} \left[\varepsilon_\parallel(z) - 1\right]\mathrm{d}z}
  {\varepsilon^\text{(bulk)} - 1} \qquad \text{and}
  \label{eq:dds-par}
  \\
  L_\perp^\text{eff} &= \frac{\int_{-L_z/2}^{L_z/2} \left[\varepsilon_\perp^{-1}(z) - 1\right]\mathrm{d}z}
  {\left(\varepsilon^\text{(bulk)}\right)^{-1} - 1}.
  \label{eq:dds-perp}
\end{align}
The resulting parallel and perpendicular dielectric dividing surfaces (DDSs) at
\(z = \pm L_\alpha^\text{eff}/2\) are shown as dashed vertical lines in
Figs.~\ref{fig:water-lipid-membrane}(d) and \ref{fig:water-lipid-membrane}(e). Their distance to the GDS defines the
dielectric interfacial shift
\(\delta_\alpha = (L_\alpha^\text{eff} - L_\text{w})/2\)\cite{starkStaticDielectricPermittivity2026}.
We find \(\delta_\parallel = -0.3 \pm 0.1\)\,Å and \(\delta_\perp = -2.7 \pm 0.3\)\,Å, i.e.,
both DDSs lie inside the GDS, the perpendicular one considerably
farther inside, which reflects the reduced perpendicular response of interfacial water. These
values are close to the shifts \(\delta_\parallel \approx -0.5\)\,Å and
\(\delta_\perp \approx -2.5\)\,Å reported previously for water at DMPC
bilayers\cite{locheUniversalNonuniversalAspects2020, starkStaticDielectricPermittivity2026}.

\subsection{Water in cylindrical nanotubes}\label{sec:application-cylinder}

\begin{figure*}
  \includegraphics{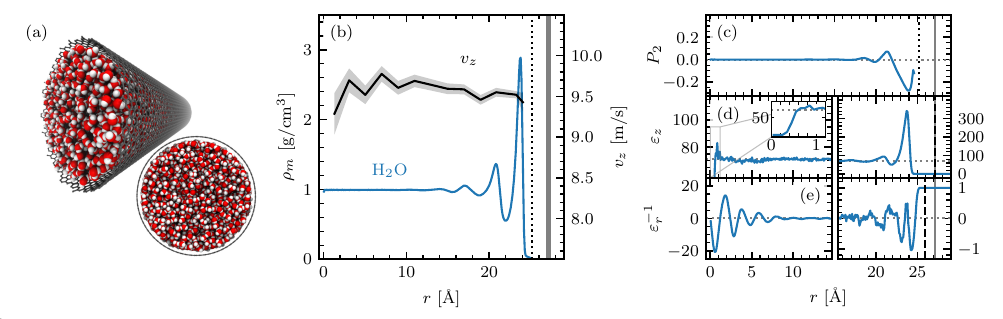}
  \caption{\label{fig:water-in-carbon-nanotube}
    (a)~Snapshots of a system with SPC/E water confined in a rigid cylindrical carbon
    nanotube (CNT) with radius \(R=27\,\text{Å}\): perspective view of three periodic images
    along the tube axis and front view. (b)~Mass density profile
    \(\rho_m\) of water (blue line, left axis) versus the radial distance
    \(r\) from the tube axis. The black line is the velocity profile \(v_z\)
    of water (right axis) from separate nonequilibrium simulations, in which a constant
    acceleration along the tube axis acts on all water atoms.
    The thick gray vertical line marks the position of the carbon atoms.
    (c)~Orientational order parameter \(P_2\) of the
    water dipole with respect to the \(r\)-axis. The dotted horizontal line marks the
    isotropic value. (d)~Axial dielectric profile \(\varepsilon_z\).
    (e)~Inverse radial dielectric profile \(\varepsilon^{-1}_r\). In
    (d) and (e), the panels are split at \(r = 15\,\text{Å}\) into two
    parts with different \(y\)-scales, given on the left and right axes,
    respectively, to resolve both the plateau of
    \(\varepsilon_z\) inside the tube and the tail of
    \(\varepsilon^{-1}_r\) toward the wall. The dotted horizontal lines in
    (d) and (e) mark the bulk values \(71.2\) and \(1/71.2\) of SPC/E water at
    \(300\,\mathrm{K}\).
    The inset in (d) magnifies the onset of \(\varepsilon_z\) close to
    the tube axis (gray box). Each panel shows only the dividing surface obtained from
    the profiles it displays: the dotted vertical lines in panels (b) and
    (c) mark the GDS, while the dashed lines in panels
    (d) and (e) mark the axial and radial DDSs, respectively. All profiles
    employ a bin width of \(0.1\,\text{Å}\), except for \(v_z\), where
    \(2\,\text{Å}\) were used in order to increase statistics.
    The shaded bands show the standard errors of the mean per bin
    (\cref{si-sec:errors-applications}).}
\end{figure*}

\noindent For the cylindrical geometry, we use a system similar to that of our previous work in
Ref.~\citenum{locheGiantAxialDielectric2019}. It consists of a water-filled armchair carbon
nanotube (CNT) centered in a rectangular simulation box. Periodic boundary conditions are
applied with a box length \(L=5.16\,\mathrm{nm}\) along the tube axis. The carbon atoms of the CNT
are held at their positions by stiff harmonic restraints, i.e., the tube is effectively
rigid, and they are unpolarizable and charge-neutral; see
\cref{fig:water-in-carbon-nanotube}(a) for simulation snapshots. The CNT has a
radius of \(R=27\,\text{Å}\), which is defined by the positions of the carbon atoms.
The number of water molecules was chosen such that the water in the tube core has the
density of bulk SPC/E water at \(300\,\mathrm{K}\) and \(1\,\mathrm{bar}\), and all
simulations were run at \(300\,\mathrm{K}\) and constant volume. For further details on the molecular dynamics simulation, see
\cref{si-sec:details-cnt} of the supplementary material.

From the MD simulations, we extract the radial mass density \(\rho_m(r)\) using the MAICoS
module \texttt{DensityCylinder}, shown as a blue line in
\cref{fig:water-in-carbon-nanotube}(b). The positions of the carbon atoms are shown as
a thick gray vertical line. The density profile shows the typical oscillations close to
the CNT wall. Additionally, we run a simulation with an applied flow
(constant acceleration \(a = 6.5 \times 10^{-5}\,\mathrm{nm\,ps^{-2}}\) acting on all
water atoms, corresponding to a pressure gradient for the incompressible water, which
yields a mean flow velocity of \(9.6\,\mathrm{m\,s^{-1}}\))
and show the profile \(v_z(r)\) of the axial center-of-mass velocity of the water
molecules as a black line. The profile shows that the velocity remains approximately
constant throughout the CNT. This near-constant velocity
profile is a signature of the large hydrodynamic slip length of water at carbon
nanotube walls\cite{bocquetNanofluidicsBulkInterfaces2010}, here much larger than the
tube radius. Such slip lengths far exceed the value of about \(8\,\mathrm{nm}\) measured
for water on graphite\cite{maaliMeasurementSlipLength2008}, while in multiwalled carbon
nanotubes with radii of \(15\) to \(50\,\mathrm{nm}\), measured slip lengths increase with
decreasing radius up to \(300\,\mathrm{nm}\)\cite{secchiMassiveRadiusdependentFlow2016}.
The slip length in our simulations is in part an artifact of the classical force field
used: classical force fields lack the quantum friction that arises from the coupling of
the charge fluctuations of water to the electronic excitations of the carbon, which
has been proposed to dominate the friction of water on carbon
surfaces\cite{kavokineFluctuationinducedQuantumFriction2022}.

From a simulation without flow, we compute the orientational order parameter
\(P_2\) of the water dipoles with respect to the radial axis with
\texttt{DiporderCylinder} and the permittivity profiles
\(\varepsilon_z(r)\) and \(\varepsilon_r^{-1}(r)\) with
\texttt{DielectricCylinder}, which evaluates the fluctuation
formulas\cite{locheGiantAxialDielectric2019}
\(\varepsilon_z(r) = 1 + c_z(r)/(\varepsilon_0 k_\text{B}T)\)
and
\(\varepsilon_r^{-1}(r) = 1 - 2\pi L r\, c_r(r)/(\varepsilon_0
k_\text{B}T)\). Here, \(c_\alpha(r) = \expval{m_\alpha(r) M_\alpha} -
\expval{m_\alpha(r)}\expval{M_\alpha}\) denotes the covariance as in the planar case,
\(M_z\) is the total dipole moment of the system along the tube axis, and
\(M_r = \int m_r(r)\,\mathrm{d}r\). The axial polarization density \(m_z(r)\) is
obtained by virtual cutting along the tube axis as in the planar case, and the radial
one from the charge \(Q(r)\) enclosed within radius \(r\) as
\(m_r(r) = -Q(r)/(2\pi L r)\). The resulting profiles are shown in
Figs.~\ref{fig:water-in-carbon-nanotube}(c)--\ref{fig:water-in-carbon-nanotube}(e). The
orientational order parameter \(P_2\), shown in \cref{fig:water-in-carbon-nanotube}(c),
oscillates close to the wall similarly to the mass density \(\rho_m(r)\). In the first
water layer at the wall, \(P_2\) drops well below the isotropic value, i.e., the water
dipoles are preferentially oriented parallel to the wall. The profile stops just below
\(25\,\text{Å}\) because no water molecules are found beyond this distance
during the simulation.

The axial permittivity profile \(\varepsilon_z(r)\) in
\cref{fig:water-in-carbon-nanotube}(d) mostly follows the variations in the density. The
inverse radial dielectric profile \(\varepsilon_r^{-1}(r)\) in
\cref{fig:water-in-carbon-nanotube}(e), in contrast, exhibits pronounced oscillations
close to the CNT axis, which are absent in \(\varepsilon_z(r)\).
As shown in
Ref.~\citenum{locheGiantAxialDielectric2019}, the same oscillations appear when bulk water
is analyzed in cylindrical coordinates, i.e., they are not caused by the CNT but by the
discreteness of water around the origin of the cylindrical coordinate system. This
origin acts like an infinitesimal wire along the tube axis, similar to the bounding
walls in planar geometry. Thus, in the cylindrical case, the dielectric profiles
oscillate close to both boundaries, i.e., the carbon atoms at the wall and the origin
of the cylindrical coordinate system.

The GDS and the DDSs can be constructed for cylindrical geometries in
the same way as for planar interfaces\cite{locheGiantAxialDielectric2019}. The GDS is
located at the radius \(R_\text{w} = [N_\text{w}/(\pi L \rho^\text{(bulk)})]^{1/2}\)
of a cylinder of bulk water that contains all \(N_\text{w}\) water molecules. For the
axial component of the dielectric profile, a step profile of bulk permittivity must reproduce the laterally
averaged displacement field along the tube axis, which yields the effective radius
\begin{equation}
  R_z^\text{eff} = \left[\frac{2\int_0^\infty r \left[\varepsilon_z(r) - 1\right]\mathrm{d}r}
  {\varepsilon^\text{(bulk)} - 1}\right]^{1/2},
  \label{eq:dds-cyl}
\end{equation}
the cylindrical analog of \(L_\parallel^\text{eff}\) in \cref{eq:dds-par}. For the radial
component, the step profile must instead reproduce the electrostatic potential drop in
the radial direction. Since \(r D_r(r)\) is constant, this drop involves
\([r\varepsilon_r(r)]^{-1}\) and has to be evaluated with respect to a reference cylinder
of radius \(R_0\) around the tube axis, which in the limit \(R_0 \to 0\) becomes the
infinitesimal wire discussed above\cite{locheGiantAxialDielectric2019}. Instead of
evaluating the potential close to the tube center, where \(\varepsilon_r^{-1}(r)\)
oscillates strongly, we choose \(R_0 = 10\)\,Å, beyond which the oscillations have
decayed and \(\varepsilon_r^{-1}(r)\) has reached its bulk value, i.e., the water inside
the reference cylinder behaves just like a reference cylinder cut out of bulk water.

Only the region outside \(R_0\) then contributes
to the shift of the dividing surface, which yields
\begin{equation}
  \int_{R_0}^{\infty} \frac{\varepsilon_r^{-1}(r) - 1}{r}\,\mathrm{d}r
  = \left[\left(\varepsilon^\text{(bulk)}\right)^{-1} - 1\right]
  \ln\frac{R_r^\text{eff}}{R_0}.
  \label{eq:dds-cyl-rad}
\end{equation}
Since the integrand equals its bulk value in the plateau, \(R_r^\text{eff}\) does not
depend on the precise choice of \(R_0\): it changes by at most \(0.16\)\,Å for
\(R_0\) between \(10\) and \(18\)\,Å, less than its statistical error. As the bulk reference,
we use the number density \(\rho^\text{(bulk)} = 0.03325\,\text{Å}^{-3}\) and the static permittivity
\(\varepsilon^\text{(bulk)} = 71.2 \pm 0.5\) of SPC/E water at \(300\,\mathrm{K}\) and
\(1\)\,bar (\cref{si-sec:details-bulk}). The water in the tube core is bulk-like: by
construction, the water density in the core equals the
bulk value (\cref{si-sec:details-cnt}), and the axial permittivity in the core
(\(2\,\text{Å} < r < 12\,\text{Å}\)), \(\varepsilon_z = 70.8 \pm 0.6\), agrees
with \(\varepsilon^\text{(bulk)}\). With these reference values, the GDS lies at
\(R_\text{w} \approx 25.1\)\,Å.
The corresponding axial
DDS lies outside the GDS, shifted by
\(\delta_z = R_z^\text{eff} - R_\text{w} = 2.0 \pm 0.1\)\,Å, which is
close to the parallel shift \(\delta_\parallel \approx 1.9\)\,Å at planar
graphene\cite{starkStaticDielectricPermittivity2026}. This agrees with the observation
that the interfacial profiles in carbon nanotubes closely resemble those at planar
graphene\cite{locheGiantAxialDielectric2019}.
The radial DDS, \(R_r^\text{eff} \approx 25.9\)\,Å, is shifted by
only \(\delta_r = R_r^\text{eff} - R_\text{w} = 0.8 \pm 0.2\)\,Å, i.e., it lies close to the
GDS, and the shift is clearly smaller than the axial one, which reflects the weaker radial
dielectric response of interfacial water compared with its axial
response\cite{locheGiantAxialDielectric2019}.

\subsection{Spherical water droplet in oil}\label{sec:application-sphere}

\begin{figure*}
  \includegraphics{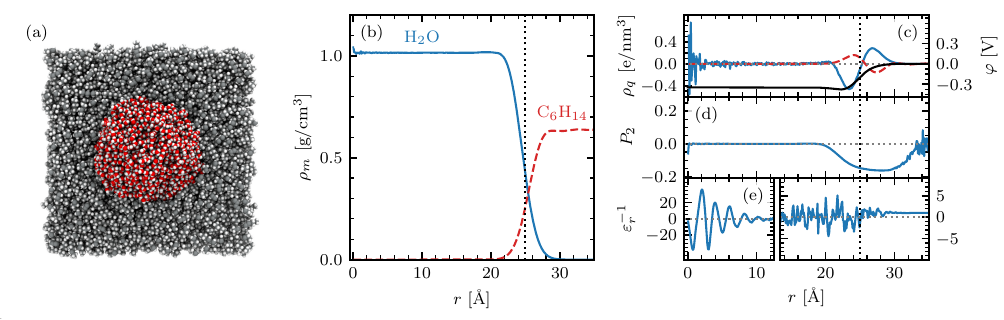}
  \caption{\label{fig:water-droplet-in-oil}
    (a)~Snapshot of the simulation of a liquid water droplet of radius
    \(R = 25\,\text{Å}\) in \(n\)-hexane at \(300\,\mathrm{K}\). Water is shown with
    red (O) and white (H) atoms, hexane with gray (C) and white (H) atoms; hexane in
    front of the droplet center is omitted.
    (b)~Mass density profiles \(\rho_m\) of water (solid blue) and
    hexane (dashed red) over the radial distance \(r\) from the droplet center.
    (c)~Charge density profiles \(\rho_q\) of water (solid blue) and hexane
    (dashed red). The black line shows the electrostatic potential \(\varphi\) (right
    axis) of both, obtained by integrating the Poisson equation in spherical
    coordinates, with \(\varphi = 0\) in bulk hexane.
    (d)~Orientational order
    parameter \(P_2\) of the water dipole with respect to the \(r\)-axis. The dotted
    horizontal line marks the isotropic value. (e)~Inverse radial dielectric
    profile \(\varepsilon^{-1}_r\) of water. The panel is split at
    \(r = 13\,\text{Å}\) into two parts with different \(y\)-scales, given on the left
    and right axes, respectively, to resolve both the oscillations close to the
    droplet center and the profile at the interface. The dotted horizontal line marks
    the bulk value \(1/71.2\) of SPC/E water at \(300\,\mathrm{K}\). The vertical dotted
    line in panels (b)--(e) marks the GDS. All profiles use bins of width
    \(0.1\,\text{Å}\).}
\end{figure*}

Having applied MAICoS to planar and cylindrical systems, we
now turn to a spherical system: a
water droplet submerged in oil, namely \(n\)-hexane. The radius of the water
droplet was chosen to be \(R=25\,\text{Å}\). To construct the system, a sphere of
radius \(R\) containing \(2176\) water molecules, i.e., SPC/E water at its bulk
density, was cut out of a box filled with randomly placed water molecules and inserted
at the center of a cubic simulation box. The remaining volume was then filled with
\(4278\) randomly placed and rotated \(n\)-hexane molecules that do not overlap with the
water, a number that corresponds to the experimental density \(\rho_m = 0.655\,\mathrm{g\,cm^{-3}}\)
of \(n\)-hexane in a cubic box of side \(4R = 100\,\text{Å}\).
The system was equilibrated with pressure coupling at \(1\,\mathrm{bar}\), which yielded a
cubic box of side \(100.9\,\text{Å}\) for the production run; all simulation details are
given in
\cref{si-sec:details-droplet} of the supplementary material. See
\cref{fig:water-droplet-in-oil}(a) for a simulation snapshot. 

Figures~\ref{fig:water-droplet-in-oil}(b) and \ref{fig:water-droplet-in-oil}(c) show the radial mass
density \(\rho_m\) and the charge density \(\rho_q\) of water and hexane calculated using
\texttt{DensitySphere}.
All profiles are computed with respect to the instantaneous center of mass of the water
droplet, which MAICoS supports via the \texttt{refgroup} parameter, so that the
diffusion of the droplet through the oil does not broaden the profiles.

Inside the droplet, the water density reaches a plateau of
\(\rho_m \approx 1.015\,\mathrm{g\,cm^{-3}}\), about \(2.0\,\%\) above the SPC/E bulk
density \(0.9947\,\mathrm{g\,cm^{-3}}\) (\cref{si-sec:details-bulk}), which we attribute to the compression of the droplet by the
Laplace pressure \(\Delta p = 2\gamma/R\) of the curved interface. With the isothermal
compressibility \(\kappa_T = 5.2 \times 10^{-5}\,\mathrm{bar^{-1}}\) of SPC/E water
(\cref{si-sec:details-bulk}), this compression corresponds to \(\Delta p \approx 390\)\,bar and
thus to an interfacial tension \(\gamma = \Delta p\, R/2 \approx 49\,\mathrm{mN\,m^{-1}}\), close to
the experimental value of \(50.4\,\mathrm{mN\,m^{-1}}\) for the water--\(n\)-hexane interface at
\(25\,^\circ\mathrm{C}\)\cite{zeppieriInterfacialTensionAlkane2001}.
At the interface, both profiles change monotonically and without the pronounced density
layering found at the rigid graphene wall
[\cref{fig:water_graph_2drdf-pdf}(c)]. The water density drops from \(90\,\%\) to
\(10\,\%\) of its plateau value within \(\approx 4\)\,Å, and the water and hexane profiles
overlap over a comparable range. These smooth sigmoidal profiles agree with those
reported for the planar water--hexane and water--vapor interfaces with the same water
and hexane force fields, where the broadening originates mostly from the intrinsic
roughness of the interfacial water layer and, to a lesser extent, from capillary waves,
whereas water at rigid graphene and graphite shows pronounced
layering\cite{locheEffectsSurfaceRigidity2022}.

As for the planar and cylindrical systems, we locate the interface by the GDS, which for
a sphere is the radius
\(R_\text{w} = [3N_\text{w}/(4\pi\rho^\text{(bulk)})]^{1/3}\) of a sphere of bulk water
containing all \(N_\text{w}\) water molecules. Using the SPC/E bulk density at
\(1\,\mathrm{bar}\) as the reference, as for the other systems, the water GDS lies at \(R_\text{w} = 25.0\)\,Å. Defining the GDS of
hexane analogously from the hexane excess with respect to its bulk density outside the
droplet places it at \(\approx 25.6\)\,Å, i.e., about \(0.6\)\,Å farther out. The two dividing surfaces thus
do not coincide, reflecting a small net density depletion at the hydrophobic
water--hexane interface.

The charge density \(\rho_q\) of water in \cref{fig:water-droplet-in-oil}(c) shows a
negative minimum of \(\approx -0.47\,\mathrm{e\,nm^{-3}}\) at \(r \approx 23.4\)\,Å, just
inside the GDS, and a positive maximum of \(\approx 0.29\,\mathrm{e\,nm^{-3}}\) at
\(r \approx 26.7\)\,Å, just outside, i.e., the water hydrogens extend farther into the
oil phase than the oxygens.
Integrating the Poisson equation in spherical coordinates over the charge densities of
water and hexane, with \(\varphi = 0\) in bulk hexane, yields the electrostatic potential
shown in \cref{fig:water-droplet-in-oil}(c). Inside the droplet, \(\varphi\) reaches a
plateau of \(\varphi = -0.35 \pm 0.05\)\,V relative to the oil. This interfacial
potential results from a contribution of \(\approx -0.62\)\,V from the water, which is
partially compensated by \(\approx +0.28\)\,V from the hexane, whose charge distribution
is likewise structured at the interface. The value agrees with the
\(\approx -0.37\)\,V reported for the planar water--hexane interface with the same force
fields and is close to the \(\approx -0.38\)\,V at graphene, whereas it is considerably
smaller in magnitude than the \(\approx -0.6\)\,V at the water--vapor
interface\cite{locheEffectsSurfaceRigidity2022}. Thus, at this droplet radius, curvature
has only a minor effect on the interfacial potential, which is instead governed by the
presence of the oil phase.

\Cref{fig:water-droplet-in-oil}(d) shows the orientational order parameter
\(P_2 = \langle 3\cos^2\theta - 1\rangle/2\) computed using \texttt{DiporderSphere},
where \(\theta\) is now the angle between the water dipole and the radial unit vector
and the average is taken over all water molecules in a radial bin.
As for the planar and cylindrical cases, \(P_2\) ranges from
\(-1/2\) for dipoles oriented perfectly tangentially to the interface to \(1\) for
dipoles oriented perfectly radially. Inside the droplet, \(|P_2| \le 2 \times 10^{-3}\) for
\(5\,\text{Å} < r < 19\)\,Å, i.e., the water is isotropic as in bulk. Orientational order sets
in at \(r \approx 20\)\,Å, about \(5\)\,Å inside the GDS, where the water density still
equals its plateau value. \(P_2\) then decreases monotonically to a minimum of
\(P_2 \approx -0.16\) at \(r \approx 28.4\)\,Å, where the water density has dropped to
about \(1.5\,\%\) of its plateau value. This minimum corresponds to
\(\langle\cos^2\theta\rangle \approx 0.22\), compared with the isotropic value \(1/3\),
i.e., the water dipoles are preferentially oriented tangentially to the interface, and
this preference is strongest for the outermost molecules that protrude into the hexane.
This is opposite to the behavior at the hydrophilic lipid membrane, where \(P_2 > 0\) close to the GDS
[\cref{fig:water-lipid-membrane}(c)], and indicates that water at a hydrophobic
interface keeps its hydrogen-bond network intact by orienting its dipoles parallel to
the interface.
Beyond \(r \approx 30\)\,Å, \(P_2\) returns toward the isotropic value. Because \(P_2\) is
a per-molecule average, it remains well defined where the water density is small, but
its statistical uncertainty grows from \(\approx 2 \times 10^{-3}\) at \(r = 30\)\,Å to
\(\approx 0.04\) at \(r = 34\)\,Å, since only a few water molecules reach this region.
The decrease of \(|P_2|\) between \(31\) and \(33\)\,Å exceeds these uncertainties; we
attribute it to water molecules that are only loosely connected to the droplet, e.g.,
at the tips of protruding water fingers or dissolved in the hexane, and are therefore
less oriented.

\Cref{fig:water-droplet-in-oil}(e) shows the inverse radial dielectric profile
computed using \texttt{DielectricSphere}, which evaluates the spherical analog of the
fluctuation formula for the cylinder\cite{schaafDielectricResponseWater2015},
\(\varepsilon_r^{-1}(r) = 1 - 4\pi r^2 c_r(r)/(\varepsilon_0 k_\text{B}T)\), with the
radial polarization density \(m_r(r) = -Q(r)/(4\pi r^2)\) and
\(M_r = \int m_r(r)\,\mathrm{d}r\). As for the nanotube
[\cref{fig:water-in-carbon-nanotube}(e)], \(\varepsilon_r^{-1}\) oscillates strongly
close to the droplet center, with amplitudes of up to \(\approx 40\) for
\(r < 10\)\,Å, since the origin of the coordinate system acts like a point-like
solute\cite{schaafDielectricResponseWater2015}. Farther out, the profile is dominated by
noise: the prefactor \(4\pi r^2\) (compared with \(2\pi L r\) for the cylinder)
amplifies the statistical error of the covariance, so that despite averaging over
\(10^6\) frames, the uncertainty of a single \(0.1\)\,Å bin grows to \(\approx 2\) at
\(r = 20\)\,Å and stays at about this value up to the GDS, two orders of magnitude above
the bulk value \(1/71.2\). Consequently, neither the bulk plateau inside the droplet nor possible sign
changes of \(\varepsilon_r^{-1}\) close to the interface, i.e., overscreening as at
planar interfaces\cite{bonthuisProfileStaticPermittivity2012,locheEffectsSurfaceRigidity2022},
can be resolved. Beyond \(r \approx 30\)\,Å, where hardly any water is present,
\(\varepsilon_r^{-1} \to 1\), since only the polarization of water enters \(m_r(r)\).
For the same reason, a radial DDS can only be estimated very
roughly. The spherical analog of the construction for the cylinder requires
\begin{equation}
  \int_{R_0}^\infty \frac{\varepsilon_r^{-1}(r) - 1}{r^2}\,\mathrm{d}r =
  \left[\left(\varepsilon^\text{(bulk)}\right)^{-1} - 1\right]
  \left(\frac{1}{R_0} - \frac{1}{R_r^\text{eff}}\right),
\end{equation}
the same integral that determines the Born solvation energy of a charge in the droplet
center\cite{schaafDielectricResponseWater2015}. For \(R_0\) between \(10\) and
\(15\)\,Å, we obtain \(R_r^\text{eff}\) between \(26\) and \(30\)\,Å with statistical
uncertainties of \(3\)--\(7\)\,Å.
Given these uncertainties, this estimate should not be overinterpreted, but it might hint
at an increased dielectric response of spherically confined water in this system.
Resolving the radial dielectric response at spherical interfaces therefore
requires either considerably longer sampling or an explicit perturbation, e.g.,
a charge placed at the droplet center.

\subsection{Two-dimensional PDF of water confined between graphene
sheets}\label{sec:application-pdf-planar}

\begin{figure*}
  \includegraphics{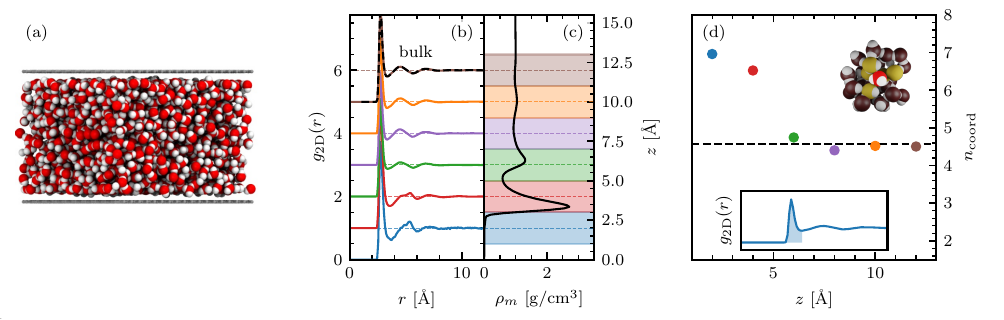}
  \caption{\label{fig:water_graph_2drdf-pdf}
    (a)~Snapshot of water confined between two graphene sheets with a separation of
    \(34\)\,Å.
    (b)~Planar O--O PDF \(g_{\text{2D}}(r)\) in slabs of width \(2\)\,Å at a distance
    \(z\) from the lower sheet, normalized by its mean at \(r > 10\)\,Å and shifted
    vertically for clarity; thin dashed lines mark \(g_{\text{2D}}(r) = 1\). The
    uppermost black dashed line shows the RDF \(g(r)\) of bulk SPC/E water.
    (c)~Mass density profile \(\rho_m\) of water; the shaded regions mark the
    slabs of (b) in the same colors.
    (d)~Coordination number \(n_\text{coord}\) (\cref{eq:ncoord}) of water in
    each slab, colored as in (b); the black dashed line shows the bulk value
    obtained from \(g(r)\).
    Lower inset: \(g_{\text{2D}}(r)\) of the slab at \(z = 8\)\,Å with the
    integration range up to the first minimum shaded.
    Upper inset: water molecules (yellow) in the first
    coordination shell of a central molecule (red); molecules farther away are shown in
    dark red. Panels (b)--(d) show only the lower half of the slit, which is symmetric
    about its midplane. The density profile and the PDFs use bins of width \(0.1\)\,Å.}
\end{figure*}

We now turn to the application of the planar PDF, calculated with \texttt{PDFPlanar}.
\Cref{fig:water_graph_2drdf-pdf} shows the planar O--O PDF of water confined between
two graphene sheets separated by \(34\,\text{Å}\), calculated in slabs of width
\(2\,\text{Å}\) at a distance \(z\) from the lower graphene sheet; the simulation details
are given in \cref{si-sec:details-graphene} of the supplementary material. Since the
in-plane density of a slab is not known a priori (\cref{sec:pdf}), we normalize each
\(p_\text{2D}(r)\) by its mean value at \(r > 10\,\text{Å}\), where correlations have
decayed, i.e.,
\(g_\text{2D}(r) = p_\text{2D}(r)/\langle p_\text{2D}\rangle_{r > 10\,\text{Å}}\), so
that \(g_\text{2D}(r) \to 1\) at large distances.

The PDF at \(z = 12\,\text{Å}\) (brown) is practically identical to the RDF of bulk water
(black dashed line), with three peaks at \(r = 2.7\,\text{Å}, 4.5\,\text{Å}\), and
\(6.8\,\text{Å}\). The PDFs at \(z = 10\,\text{Å}\) (orange) and \(z = 8\,\text{Å}\)
(purple) differ only marginally from it. Closer to the interface, a slight change can be
observed at \(z = 6\,\text{Å}\) (green): the peak positions are similar to those of
bulk water, but the first peak is slightly higher and the second peak slightly lower.
This hints at an increasing in-plane structuring of the water toward the interface.
At \(z = 4\,\text{Å}\) (red), the second peak is shifted to \(r = 5.4\,\text{Å}\).
Directly at the interface, at \(z = 2\,\text{Å}\) (blue), where the water density is
low, the PDF resembles that at \(z = 4\,\text{Å}\), with the second peak split into two
maxima at \(r \approx 4.9\) and \(5.4\,\text{Å}\).

\Cref{fig:water_graph_2drdf-pdf}(d) shows the coordination number of each slab, which is
obtained from the planar PDF in analogy to the three-dimensional case as
\begin{equation}
  \label{eq:ncoord}
  n_\text{coord} = 4\pi\rho^\text{(bulk)} \int_0^{r_\text{min}} r^2\, g_\text{2D}(r)\,
  \mathrm{d}r,
\end{equation}
where \(r_\text{min}\) is the position of the first minimum of \(g_\text{2D}(r)\) and
\(\rho^\text{(bulk)} = 0.03325\,\text{Å}^{-3}\) is the number density of bulk SPC/E water
at \(300\,\text{K}\) (\cref{si-sec:details-bulk}).
\(n_\text{coord}\) is thus the number of neighbors a molecule would have in water of
bulk density if the correlations within the plane held in all directions. For the slabs at
\(z \geq 6\,\text{Å}\), where this assumption holds, \(n_\text{coord} \approx 4.4\)--\(4.7\),
in line with the value of \(4.6\) obtained from the RDF of bulk SPC/E water. Closer to the
interface, \(n_\text{coord}\) increases to \(\approx 6.5\) at \(z = 4\,\text{Å}\) and
\(\approx 7\) at \(z = 2\,\text{Å}\). These larger values indicate not
that a molecule has more neighbors, but rather that its neighbors are
concentrated in the plane parallel to the graphene sheet.

Based on these findings, we now discuss the structure of the interfacial water.
The first peak of the PDF remains at
\(r = 2.7\,\text{Å}\), the O--O distance of a hydrogen-bonded pair, but its height
increases from about \(3\) to about \(4\), and at \(z = 4\,\text{Å}\) the first minimum
shifts from \(3.35\) to \(3.55\,\text{Å}\). Moreover, the second peak moves from
\(4.5\,\text{Å}\), the distance of second neighbors in a tetrahedral network, to about
\(5.4\,\text{Å}\), i.e., nearly twice the hydrogen-bond distance, which indicates that the angle
between neighboring hydrogen bonds widens within the plane. The split of the second
peak at \(z = 2\,\text{Å}\) into maxima at \(\approx 4.9\) and \(5.4\,\text{Å}\) is
consistent with this picture: in a planar hexagonal ring with an O--O distance
\(d = 2.7\,\text{Å}\), second and third neighbors lie at \(\sqrt{3}\,d \approx
4.7\,\text{Å}\) and \(2d \approx 5.4\,\text{Å}\), whereas a tetrahedral network yields
\(\approx 4.5\,\text{Å}\). As the maximum at \(4.9\,\text{Å}\) is the less pronounced
one, the interfacial layer appears to form a disordered network of planar hydrogen-bonded rings
rather than an ordered hexagonal lattice.
These observations indicate
that the hydrogen-bond network flattens near the interface: as the water molecules
cannot penetrate the graphene sheet, they lack neighbors on the side of the sheet and
arrange their hydrogen bonds within the plane parallel to it.

The slab-wise planar PDF thus resolves how the in-plane structure of water changes with
the distance from the interface, information that neither the density profile nor the
three-dimensional RDF provides.

\subsection{Angular and axial PDFs of water confined in carbon nanotubes}\label{sec:application-pdf-cylinder}

\begin{figure*}
  \centering
  \includegraphics{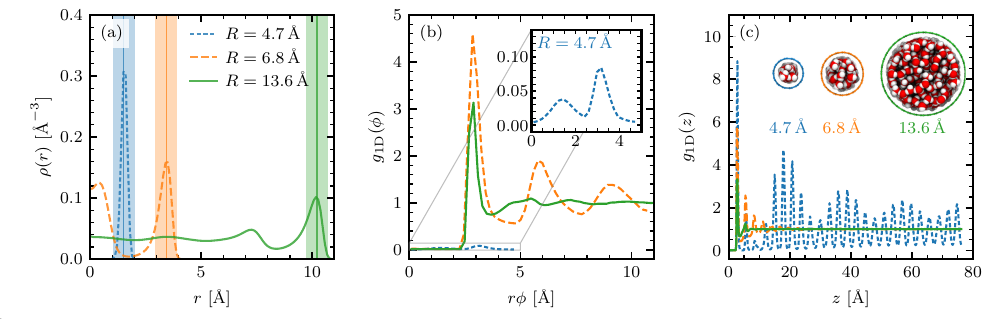}
  \caption{\label{fig:water_graph_cyl_pdf}
    (a)~Number density profiles \(\rho(r)\) of water molecules as a function of the
    distance \(r\) from the axis of the \((7,7)\), \((10,10)\), and \((20,20)\) armchair
    nanotubes (bins of width \(0.1\)\,Å), with the corresponding radii given in the
    legend. The shaded regions mark the radial slices of width \(1\)\,Å in which the
    PDFs are calculated, in bins of width \(0.2\)\,Å in \(r\phi\) and \(z\).
    (b)~Angular PDF \(g_{\text{1D}}(\phi)\) of water molecules as a function of the arc
    length \(r\phi\) at the slice center \(r\), normalized by the mean of
    \(p_\text{1D}(z)\) at \(z > 20\)\,Å (see text). The inset enlarges \(g_{\text{1D}}(\phi)\) for \(R = 4.7\)\,Å, which is
    barely visible on the main scale (gray box).
    (c)~Axial PDF \(g_{\text{1D}}(z)\), normalized as in (b). The snapshots show front views of the
    three nanotubes to scale, labeled with their radii; the carbon atoms are colored as
    the corresponding profiles.}
\end{figure*}

Finally, we apply \texttt{PDFCylinder} to water confined in three armchair nanotubes
with radii \(R = 4.7\), \(6.8\), and \(13.6\)\,Å (\cref{fig:water_graph_cyl_pdf}); the
simulation details are given in \cref{si-sec:details-cnt-pdf} of the supplementary
material. The radial number density profiles in \cref{fig:water_graph_cyl_pdf}(a),
computed with \texttt{DensityCylinder}, show that the arrangement of water depends
strongly on the tube radius. In the narrowest tube, the water forms a single layer at
\(r \approx 1.5\)\,Å from the axis. For \(R = 6.8\)\,Å, a layer at \(r \approx 3.5\)\,Å
surrounds a chain of molecules close to the axis, whereas for \(R = 13.6\)\,Å several
layers form, with the contact layer at \(r \approx 10.2\)\,Å and a density close to the
bulk value near the axis. The PDFs are calculated for the water molecules in a radial
slice of width \(1\)\,Å centered on the density maximum of the outermost water layer
(shaded regions). The angular PDF counts pairs at the same axial position, i.e., around
the circumference, and the axial PDF pairs at the same angular position, i.e., along a
line parallel to the tube axis. Two molecules count as being at the same radial, axial,
or angular position if their radial distances from the axis, their axial positions, or
their positions along the circumference differ by less than \(0.1\)\,Å, the default
slice width \texttt{drwidth} of \texttt{PDFCylinder}. Since both count pairs at the same radial position,
while the density varies strongly within these thin layers, dividing them by the mean
number density of the slice does not give PDFs that tend to unity for uncorrelated
molecules. As for the planar PDFs, we therefore normalize both by the mean 
\(p_\text{1D}(z)\) at large distances,
\(g_\text{1D}(\phi) = p_\text{1D}(\phi)/\langle p_\text{1D}(z)\rangle_{z > 20\,\text{Å}}\)
and \(g_\text{1D}(z) = p_\text{1D}(z)/\langle p_\text{1D}(z)\rangle_{z > 20\,\text{Å}}\),
which is also the value that \(p_\text{1D}(\phi)\) tends to for uncorrelated molecules.
To compare the different radii, \(g_\text{1D}(\phi)\) is shown as a function of the arc
length \(r\phi\) at the slice center \(r\).

In the widest tube, both PDFs
[Figs.~\ref{fig:water_graph_cyl_pdf}(b) and \ref{fig:water_graph_cyl_pdf}(c)] show a
first peak at \(\approx 2.8\)\,Å, the O--O distance
of hydrogen-bonded neighbors, a weak second peak at \(\approx 5.5\)\,Å, and
decay to unity beyond \(\approx 8\)\,Å.
The contact layer is thus liquid-like with
short-ranged order, and its second-neighbor distance of about twice the hydrogen-bond
distance resembles that in the contact layer at a planar graphene sheet
(\cref{sec:application-pdf-planar}). With decreasing radius, the order becomes more
pronounced. For \(R = 6.8\)\,Å, \(g_\text{1D}(\phi)\) exhibits a sharp first peak of
height \(\approx 4.6\) at \(r\phi \approx 2.9\)\,Å, followed by peaks at \(5.8\) and
\(8.9\)\,Å, i.e., at multiples of the hydrogen-bond distance up to the largest possible
arc length \(\pi r \approx 10.8\)\,Å. The molecules in the outer layer thus form rings of
hydrogen-bonded neighbors around the circumference. The peaks of \(g_\text{1D}(z)\) at
multiples of \(\approx 2.8\)\,Å decay within \(\approx 20\)\,Å, i.e., these rings stack
along the axis with short-ranged correlations, reminiscent of the ice nanotubes of
stacked rings found in carbon nanotubes\cite{kogaFormationOrderedIce2001}.
In the narrowest tube, in contrast,
\(g_\text{1D}(\phi)\) nearly vanishes, i.e., hardly any two molecules share the same
axial position. Instead, \(g_\text{1D}(z)\) shows a pronounced first peak of height
\(\approx 9\) at \(2.9\)\,Å and further peaks spaced by \(\approx 2.8\)\,Å, whose heights
are modulated with a period of \(\approx 19\)\,Å and which persist up to half the box
length, the largest accessible distance. The water forms a helical chain (see the
snapshot of the water without the CNT in \cref{si-fig:snapshot-cnt-r7} of the
supplementary material). Such quasi-one-dimensional, ordered water is known from narrow
nanotubes\cite{hummerWaterConductionHydrophobic2001, kogaFormationOrderedIce2001}.

The angular and axial PDFs thus resolve the structure of confined water separately
around the circumference and along the axis of the tube, which reveals how the
interfacial layer changes from a liquid-like to a quasi-one-dimensional ordered
structure with decreasing tube radius.

\section{Conclusion}
\label{sec:conclusion}

We have presented MAICoS, a versatile framework for analyzing interfacial and confined
systems from molecular simulations. The sustainable development of MAICoS is supported
by its existing international user base and by its integration into the
MDAnalysis ecosystem as an MDAKit\cite{alibayMDAKitsFrameworkFAIRCompliant2023}.
Its object-oriented design supports planar,
cylindrical, and spherical geometries, enabling consistent and transferable analysis
across diverse physical environments. Generic geometric base classes and customizable
weighting functions make it easy to extend the already broad set of observables,
which includes density, velocity, orientation, and
dielectric profiles as well as PDFs. We have demonstrated its capabilities for water
at lipid bilayers, in carbon nanotubes, between graphene sheets, and in a droplet in
oil, including spatially resolved PDFs. MAICoS provides
physically meaningful profiles and gives insight into the structural and dynamic
behavior of molecules at interfaces. Its flexible interface allows users to perform 
analyses with minimal input while providing sensible defaults for the
customizable parameters (e.g., bin width or reference group), making MAICoS both
user-friendly and adaptable. 

By providing structured, well-documented output, MAICoS facilitates the
reproducibility of results and supports adherence to the FAIR principles.
In this spirit, we provide the full pipeline of this work, from the simulation setup
through the analysis to the publication-ready figures, in an openly available paper
repository\cite{stoossDataMAICoSToolkit2026}.

A central contribution of MAICoS beyond the analysis modules themselves is its
extensive test suite. Besides conventional unit tests, which verify individual code
components, it comprises what we call \emph{physical unit tests}: every analysis
module is checked against systems with analytically known results, such as the density
profiles of regularly arranged molecules or the polarization density of single dipoles
with prescribed orientation, whose volume integral has to equal their total dipole
moment. These tests ensure
that MAICoS reproduces the correct physics rather than merely producing numerically
consistent output. Run continuously in the CI pipeline, they safeguard the
reliability of all modules as the code base evolves.

Besides all details of the user interface, the online
documentation\cite{maicosdeveloperteamMAICoSMolecularAnalysis2026} provides further
explanations and commented examples, including an example of how to write a new analysis
class, and we encourage users to implement their own. A possible future extension along these lines is a
position-resolved hydrogen-bond analysis, quantifying, e.g., the number and
orientation of hydrogen bonds as a function of the distance to an interface. Users
who consider their analysis relevant to the broader community are welcome to
contribute it to MAICoS through pull requests, so that it benefits from the same
testing and documentation infrastructure.

Beyond MAICoS itself, we are building a broader ecosystem of packages within our
\texttt{atomistic-lab} organization\cite{atomisticlabdevelopmentteamAtomisticlab2026}.
Further analysis packages built on MAICoS, such as
\texttt{spectrumkit}\cite{stoossSpectrumkit2026} for dielectric spectra and
\texttt{scatterkit}\cite{fischerScatterkit2026} for small-angle X-ray scattering and
structure factors, address observables beyond spatially resolved profiles. On the simulation-setup side,
\texttt{solvate}\cite{fischerSolvate2026} complements these tools as a lightweight
Python package, based on MDAnalysis, that builds initial configurations by filling
rectangular, cylindrical, or spherical regions with solvent or solute molecules. Together, these packages aim to cover the full workflow from
system preparation to the analysis of interfacial and confined systems.

\section*{Supplementary Material}

See the supplementary material for the accumulation of observable statistics and the
error estimation in MAICoS, the derivation of the pair distribution functions, and the
details of the molecular dynamics simulations.

\begin{acknowledgments}
We thank J.~F. Schulz for his initial contributions to this package and many
fruitful discussions. P.L. and A.S. thank Roland R. Netz for the opportunity to start
this project under his supervision. The authors acknowledge funding by the German
Research Foundation (DFG) under Germany's Excellence Strategy EXC 2075/1 (390740016), EXC
2089/2 (390776260), EXC 3120/1 (533771286), SFB 1313 (327154368) and SFB 1333
(358283783).
We acknowledge support from the Stuttgart Center for Simulation Science (SimTech) and
from the state of Baden-Württemberg through bwHPC.
\end{acknowledgments}

\section*{Author Declarations}

\subsection*{Conflict of Interest}

The authors have no conflicts to disclose.

\subsection*{Author Contributions}

H.S.\ and P.L.\ contributed equally to this work.
\textbf{Henrik Stooß}: Conceptualization (equal); Data curation (lead);
Formal analysis (lead); Investigation (lead); Methodology (equal);
Project administration (equal); Software (equal); Validation (equal);
Visualization (lead); Writing -- original draft (equal);
Writing -- review \& editing (equal).
\textbf{Philip Loche}: Conceptualization (equal); Funding acquisition (supporting);
Methodology (equal); Project administration (equal); Software (equal);
Validation (equal); Writing -- original draft (equal);
Writing -- review \& editing (equal).
\textbf{Adyant Agrawal}: Methodology (supporting); Software (supporting);
Validation (supporting); Writing -- review \& editing (equal).
\textbf{Maximilian Becker}: Methodology (supporting); Software (supporting);
Validation (supporting); Writing -- review \& editing (equal).
\textbf{Kira Fischer}: Methodology (supporting); Software (supporting);
Validation (supporting); Writing -- review \& editing (equal).
\textbf{Simon Gravelle}: Methodology (supporting);
Software (supporting); Validation (supporting);
Writing -- review \& editing (equal).
\textbf{Philipp Stärk}: Methodology (supporting); Software (supporting);
Validation (supporting); Writing -- review \& editing (equal).
\textbf{Alexander Schlaich}: Conceptualization (equal); Funding acquisition (lead);
Methodology (equal); Project administration (equal); Software (equal);
Supervision (lead); Validation (equal); Writing -- original draft (equal);
Writing -- review \& editing (equal).

\section*{Data Availability Statement}

The data that support the findings of this study are openly available in
Zenodo\cite{stoossDataMAICoSToolkit2026}.
MAICoS is openly available for Linux, macOS, and Windows via PyPI or conda-forge. The source
code is openly available at \url{https://github.com/atomistic-lab/maicos}.
All data shown in this work were analyzed with MAICoS version 0.13.2.

\bibliography{references}

\ifappendsi
  \appendsipages
\fi

\end{document}